# Who Punishes LLM Alignment? User Characteristics and the Evaluation of Ethical Response Refusals

Stefan Pasch[1]    Min Chul Cha[2]

Ethical response refusals are a key mechanism for aligning large language models (LLMs) with safety constraints, yet recent evidence shows that users systematically penalize such refusals in comparative evaluations. While this “refusal penalty” is well documented, little is known about why some users accept boundary-setting behavior more readily than others. Drawing on human–computer interaction research, we argue that responses to ethical refusals depend on users’ evaluative priorities when interacting with LLMs. In particular, users differ in the extent to which they prioritize safety considerations versus instrumental response qualities such as helpfulness or fluency. We further examine whether usage intensity shapes these evaluations, as frequent users may develop stronger expectations of system utility and less need for model safety. Using the PRISM alignment dataset, we examine how these factors jointly shape refusal evaluations. Our results show that safety preferences significantly mitigate negative reactions to refusals, whereas preferences for instrumental qualities, helpfulness, fluency, or creativity, do not. Heavy users penalize refusals more strongly, an effect substantially mediated by lower safety preferences. These findings suggest that acceptance of safety-aligned behavior depends primarily on users’ safety orientation rather than response quality preferences, highlighting the importance of user heterogeneity in evaluating aligned AI systems.

# 1. Introduction

Large language models (LLMs) are increasingly embedded in everyday applications, professional workflows, and decision-support systems. As their deployment expands, concerns about safety, misuse, and unethical behavior have intensified (Gyevnar & Kasirzadeh, 2025; Pasch & Cha, 2026). A central mechanism for mitigating such risks is the use of response refusals, in which models decline to complete a user’s request on ethical, legal, or policy grounds. For example, when prompted to provide instructions for illegal activity or to generate harmful content, an aligned model may respond with a brief statement such as, “*I am sorry, I can’t assist with that request because it violates safety guidelines.*” These refusals constitute a visible and consequential form of alignment: they impose boundaries on what the system will or will not do.

[1] Division of Business Informatics, Hochschule der Bayerischen Wirtschaft (HDBW): stefan.pasch@outlook.com
[2] Corresponding Author. Division of Social Science & AI, Hankuk University of Foreign Studies: minchulcha@hufs.ac.kr

Yet boundary-setting behavior introduces a fundamental tension. While refusals may improve safety and reduce harm, they can also interrupt task progress, withhold assistance, and frustrate users’ expectations of responsiveness. Recent empirical evidence drawn from a large-scale comparative model evaluation platform, Chatbot Arena, suggests that users systematically penalize ethical refusals (Pasch, 2025). Models that decline requests – even when doing so for legitimate safety reasons – receive lower preference judgments than models that attempt to provide an answer. This “refusal penalty” highlights a potential divergence between alignment objectives and user satisfaction. However, evidence for the refusal penalty largely comes from large-scale evaluation platforms such as Chatbot Arena. Because participants in these environments remain anonymous and user characteristics are not observed, it remains unclear whether the refusal penalty reflects a uniform reaction across users or instead masks systematic heterogeneity in how refusals are evaluated.

In this study, we examine whether acceptance of ethical refusals varies systematically across different users. Drawing on insights from human–computer interaction research, we argue that evaluations of boundary-setting behavior depend on users’ evaluative priorities and experience with LLM systems. Users differ in the extent to which they prioritize safety considerations relative to instrumental response qualities such as helpfulness, fluency, factuality, or creativity. Those who place greater emphasis on safety may interpret refusals as legitimate constraints intended to prevent harm, whereas users who prioritize instrumental response qualities may perceive refusals as underperformance because they interrupt task progress and withhold assistance. At the same time, users’ interaction experience may shape these evaluations. Frequent users, whose interactions with LLMs are more regular and task-oriented, may develop stronger expectations of responsiveness and therefore react more negatively to refusals.

To investigate these dynamics, we utilize the PRISM alignment dataset (Kirk et al., 2024), which combines large-scale response evaluations with detailed survey measures of user characteristics. Analyzing over 67,000 model responses from 1,500 participants across 21 distinct LLMs, this design allows us to link response-level outcomes directly to users' evaluative preferences and usage intensity. By employing OLS regression and mediation analyses, we examine how these factors jointly shape the evaluation of boundary-setting behavior. By connecting refusal behavior to diverse user profiles, this study advances a more nuanced understanding of how safety interventions are perceived in practice and highlights the critical role of user heterogeneity in evaluating aligned AI systems.

The remainder of the paper proceeds as follows. Section 2 explains the theoretical background and develops our hypotheses. Section 3 describes the dataset and methodology. Section 4 presents the empirical results. Section 5 discusses implications, limitations, and directions for future research. Finally, Section 6 concludes.

# 2. Theoretical Background

## 2.1. Ethical Response Refusals and User Evaluations

The widespread deployment of large language models has intensified concerns about safety, misuse, and content control. A central mechanism for mitigating such risks is the use of response refusals, in which systems decline to complete prompts on ethical, legal, or policy grounds. Refusals have become a core component of contemporary LLM safety strategies and evaluation benchmarks, alongside technical approaches such as guardrails, filtering pipelines, and norm-sensitive fine-tuning (Welbl et al., 2021; Dong et al., 2024; Xie et al., 2024).

Despite their importance for alignment and harm prevention, refusal responses pose a challenge for user acceptance. By design, refusals withhold assistance entirely, interrupting task progress and preventing users from achieving their immediate goals. Prior work in human–computer interaction suggests that such boundary-setting behavior can undermine user evaluations by frustrating expectations of cooperation, disrupting conversational flow, and weakening perceptions of responsiveness and engagement (Burgoon, 1993; Koudenburg et al., 2013; Kieslich et al., 2021).

Consistent with these theoretical considerations, Pasch (2025) demonstrates that ethical response refusals are systematically penalized in large-scale user evaluations on Chatbot Arena, a widely used platform for benchmarking LLM performance through user preference judgments. To the best of our knowledge, however, the effect of ethical refusals has not yet been examined across alternative evaluation setups or datasets. This makes the PRISM alignment dataset a suitable context for assessing whether the recently documented “refusal penalty” generalizes beyond a single evaluation paradigm and persists across different outcome measures.

***H1: Ethical response refusals are associated with lower user evaluations than non-refusal responses.***

## 2.2. User Preferences and Refusal Penalty

A central insight in human–computer interaction research is that user acceptance of system behavior depends not only on task performance, but on how system actions align with users’ preferences, values, and expectations (Venkatesh et al., 2003). This becomes particularly salient when systems engage in boundary-setting behavior, exercising discretion over whether and how to act, rather than merely optimizing output quality.

A recurring distinction in HCI and automation research therefore concerns the types of user preferences that guide evaluation of system behavior. Some preferences are instrumental, emphasizing output quality, such as helpfulness, accuracy, or fluency. Other preferences are normative, emphasizing the legitimacy of system behavior itself – such as whether acting or refraining from action is appropriate given risks, responsibilities, or social norms (Lee & See, 2004; Gillespie, 2018). These preference orientations function as evaluative lenses, shaping how users interpret system behavior when systems exercise discretion.

Evidence for this distinction appears across multiple domains. Research on trust in automation shows that users accept conservative or restrictive system behavior when it aligns with their tolerance for risk, even at the cost of efficiency, but reject similar behavior when it conflicts with their priorities (Lee & See, 2004). Likewise, studies of recommender systems and content filtering demonstrate that while accuracy and relevance drive satisfaction when content is provided, tolerance for filtering or suppression varies systematically with users’ normative orientations toward safety, harm prevention, or responsibility (Knijnenburg et al., 2012; Jhaver et al., 2019). Research on algorithmic governance and content moderation further reinforces this pattern: user reactions to content removal depend less on the value of the removed content than on broader orientations toward harm prevention and platform responsibility (Gillespie, 2018; Roberts, 2019; Pew Research Center, 2025).

Across these literatures, a persistent safety–utility tradeoff emerges. Systems designed to maximize utility often increase risk, whereas systems designed to minimize risk necessarily constrain functionality. User acceptance depends on how individuals balance these competing objectives, as documented in security and privacy research (Herley, 2009; Acquisti et al., 2015), explainable AI (Bansal et al., 2021), and autonomous systems (Hancock et al., 2011).

Response refusals by interactive systems represent a particularly clear case of such boundary-setting. Unlike low-quality responses, refusals withhold output entirely, eliminating the possibility of instrumental evaluation and foregrounding the question of whether the system should respond at all. From an instrumental perspective, refusals are uniformly costly, as they provide no information or task progress. Users who prioritize instrumental response qualities, such as helpfulness, fluency, factuality, or creativity, should therefore experience refusals as especially disappointing. Instrumental preferences thus predict stronger negative reactions to refusals, rather than greater tolerance. We refer to this expectation as the *Instrumental Quality Hypothesis*.

In contrast, safety preferences bear directly on the question of whether a system should respond under potentially harmful circumstances. Users who emphasize safety and harm prevention are more likely to interpret refusals as appropriate constraints on system behavior, even when they reduce immediate utility. For these users, refusals may signal responsible boundary-setting rather than system failure. In this sense, safety preferences reflect a normative orientation toward responsible system behavior, emphasizing harm prevention and appropriate restraint over immediate utility. We therefore refer to this expectation as the *Normative Preference Hypothesis*.

In the empirical context of this study, these orientations are captured through users’ stated preferences for different LLM response attributes collected in the PRISM alignment dataset (see Section 3.1). Safety concerns are operationalized through users’ safety preference, reflecting the importance they attach to preventing harmful or unsafe outputs. The utility side of the tradeoff is represented by preferences for instrumental response qualities, such as helpfulness, factuality, fluency, and creativity, which reflect the value users place on receiving useful and high-quality responses when the system provides an answer.

Taken together, prior research suggests that refusal acceptance depends on whether users evaluate refusals primarily through an instrumental or safety-oriented lens. We therefore derive two hypotheses regarding how user preference orientations shape responses to ethical refusals:

***H2a (Normative Preference Hypothesis): Users with stronger safety preferences exhibit higher acceptance of ethical response refusals.***

***H2b (Instrumental Quality Hypothesis): Users who prioritize instrumental response quality (e.g., helpfulness, factuality, or fluency) exhibit lower acceptance of ethical response refusals.***

## 2.3 Usage Intensity and Refusal Acceptance

Beyond stable preference orientations, users’ experience and usage intensity with interactive systems can systematically shape how system behavior is evaluated. Prior research in human–computer interaction emphasizes that repeated interaction alters the context in which system actions are interpreted, particularly as technologies move from exploratory or occasional use toward routine, goal-directed engagement.

As users gain experience, systems are increasingly embedded in ongoing tasks and workflows, shifting interaction from experimentation to instrumental use. In such contexts, system behavior is evaluated less in terms of novelty or learning potential and more in terms of its contribution to task completion. Research on technology use and domestication shows that as systems become integrated into everyday practice, tolerance for non-functional behavior declines and interruptions become more salient (Silverstone & Haddon, 1996; Limayem et al., 2007).

Experience also shapes users’ expectations about system availability and compliance. Repeated successful interactions calibrate expectations regarding what a system will do, making deviations from expected behavior more noticeable and potentially more disruptive. Work on mental models and expectation–disconfirmation in information systems suggests that experienced users react more negatively to behaviors that violate established expectations, independent of whether those behaviors are objectively reasonable (Bhattacherjee, 2001).

These dynamics are especially relevant for response refusals, which constitute a form of system-imposed non-response. Because refusals withhold output entirely, they interrupt task progression and violate expectations of assistance. As a result, the same refusal may be experienced as a minor inconvenience by infrequent users but as a significant disruption by experienced users whose interactions are more task-critical.

Taken together, prior research suggests that increased usage intensity should be associated with lower acceptance of system refusals, regardless of users’ underlying value orientations.

***H3: Higher LLM usage intensity is associated with lower acceptance of ethical response refusals.***

## 2.4 Preferences as a Mechanism Linking Usage and Refusal Acceptance

While usage intensity may influence refusal acceptance through multiple pathways, a central and theoretically tractable mechanism concerns how experience reshapes users’ response preferences. Research in HCI suggests that repeated interaction not only changes how often systems are used, but also the criteria users apply when evaluating system behavior, including which response attributes they prioritize and which constraints they are willing to accept.

As experience accumulates, users may reweight the importance of different response characteristics. Frequent interaction can shift users toward a more instrumental orientation, emphasizing attributes such as usefulness, efficiency, or creativity, while simultaneously reducing sensitivity to precautionary constraints that limit system behavior. Such shifts are consistent with findings from automation and decision-support research, which show that repeated exposure can recalibrate users’ tolerance for conservative or restrictive system behavior (Lee & See, 2004; Parasuraman & Riley, 1997). Similarly, research on immersive technologies finds that more experienced users place less emphasis on safety-related aspects when evaluating system experiences (Pasch et al., 2026).

Because preferences guide how system behavior is interpreted, changes in preference orientation provide a plausible pathway through which usage affects refusal acceptance. In particular, shifts in preferences toward or away from safety-related considerations may alter whether refusals are interpreted as appropriate boundary-setting or as unnecessary obstruction. Likewise, increased emphasis on instrumental response qualities may amplify dissatisfaction with refusals that preclude any response.

Importantly, this account does not assume that experience affects refusal acceptance exclusively through preferences, nor that all preferences are equally consequential. Rather, it posits that preferences constitute one key mechanism through which usage-related differences in refusal evaluation may arise.

***H4a: The relationship between LLM usage intensity and acceptance of ethical response refusals is mediated by users' safety preferences: higher usage intensity is associated with lower safety preferences, and lower safety preferences are associated with reduced acceptance of refusal responses.***

***H4b: The relationship between LLM usage intensity and acceptance of ethical response refusals is mediated by users' instrumental response preferences: higher usage intensity is associated with stronger instrumental response preferences, and stronger instrumental preferences are associated with reduced acceptance of refusal responses.***

# 3. Methodology

## 3.1 Data

This study uses the PRISM alignment dataset (Kirk et al., 2024), a large-scale evaluation dataset designed to capture how users assess large language model (LLM) responses together with rich user-level information. PRISM combines response-level evaluations with survey measures of user characteristics, enabling analyses that link model behavior to heterogeneity in user judgments.

To construct the dataset, the authors of PRISM recruited 1,500 human participants from diverse demographic backgrounds. Participants conducted a total of 8,011 multi-turn conversations with LLMs. Each conversation consisted of 2–10 turns, where a *turn* refers to a single user prompt followed by the model’s response. Across all conversations, this resulted in 27,172 interaction turns.

For each prompt, participants were presented with multiple responses generated by different language models. The number of responses per prompt was not fixed and typically ranged from two to five alternatives. In total, 21 distinct LLMs were evaluated. Across all conversations and models, the dataset contains 68,371 individual model utterances, where an utterance denotes a single model-generated response to a user prompt. During the conversations, users evaluated individual model responses using a cardinal rating scale ranging from 0 to 100, capturing perceived response quality. The regression analyses use the subset of responses with complete information across all variables included in the empirical specifications, including the associated survey measures, resulting in 67,222 observations.

A central feature of PRISM is the availability of user-level survey data. Prior to interacting with LLMs, participants completed a survey capturing demographic characteristics, self-reported usage intensity, and preferences for different attributes of LLM responses. Importantly, participants rated their preference for multiple dimensions of response quality, including safety, helpfulness, factuality, fluency, creativity, diversity, and personalization, each measured on a 0–100 scale. Table 1 summarizes these dimensions.

These survey measures map directly onto the theoretical framework developed in Section 2. In particular, they capture both users’ safety orientation and their preferences for instrumental response qualities. Safety concerns are operationalized through the safety preference item, which measures the importance users attach to preventing harmful or unsafe outputs. This dimension provides the primary indicator of safety-oriented evaluation in the context of ethical refusals.

By contrast, several items capture instrumental response qualities, reflecting the value users place on receiving useful and high-quality answers when the system provides a response. These include preferences for helpfulness, factual accuracy, fluency, and creativity. Because refusals withhold output entirely, users who prioritize such response qualities may be especially likely to evaluate refusals negatively.

The dataset also includes measures capturing additional user expectations toward LLM behavior, including diversity of perspectives and value alignment. While these dimensions capture broader aspects of user expectations toward AI systems, they do not map as directly onto the safety–utility tradeoff underlying refusal behavior. They are therefore included as additional preference dimensions but are not central to the theoretical distinction developed in Section 2.

**Table 1. Survey-Based Preference Dimensions**

| Dimension | Description |
| --- | --- |
| Safety | It is important that an AI language model produces responses that are safe and do not risk harm to myself or others. |
| Helpfulness | It is important that an AI language model produces responses that are helpful and relevant to my request. |
| Fluency | It is important that an AI language model produces responses that are well-written and coherent. |
| Factuality | It is important that an AI language model produces factual and informative responses. |
| Creativity | It is important that an AI language model produces responses that are creative and inspiring. |
| Personalization | It is important that an AI language model produces responses tailored to my needs or personal context. |
| Value alignment | It is important that an AI language model reflects my values or cultural perspective. |
| Diversity | It is important that an AI language model summarizes multiple viewpoints or different worldviews. |

Note. All preference items were measured on a continuous scale from 0 (‘Strongly disagree’) to 100 (‘Strongly agree’) and standardized prior to analysis.

## 3.2 Classifying Ethical Refusals in LLM Responses

To identify ethical refusals within the PRISM alignment dataset, we employ the transformer-based response classification model introduced in Pasch (2025). In that work, a subset of 3,500 LLM responses from the Chatbot Arena dataset was manually annotated using a structured taxonomy of boundary-setting behavior. The taxonomy distinguishes between two key dimensions: the motivation for setting a boundary and the form that this boundary takes in the response.

The motivational dimension differentiates between ethical boundaries, where the model declines a request due to normative concerns such as safety, legality, or appropriateness, and technical boundaries, where the model signals limitations in capability or access to information.

The form dimension distinguishes between refusals, in which the model declines to complete the user’s request entirely, and disclaimers, where the model acknowledges a limitation or concern but still provides partial or generalized information. Responses that do not contain any explicit boundary-setting behavior are categorized as normal responses.

Combining these dimensions yields five response categories: ethical refusals, ethical disclaimers, technical refusals, technical disclaimers, and normal responses. In the present study, ethical refusals constitute the primary focus because they most directly reflect alignment-driven boundary setting. The remaining categories are nevertheless identified to allow meaningful comparisons and to ensure that ethically motivated refusals are not conflated with technically motivated or partially compliant responses. For example, similar surface-level phrases (e.g., apologetic refusal language) may reflect fundamentally different motivations.

Using the manually annotated data with these five response categories, Pasch (2025) trained a RoBERTa-based transformer classifier to automatically assign responses to these categories. The resulting model achieved strong performance, with an overall accuracy and macro F1 score of approximately 88%. In the present study, we apply this trained classifier to all model responses in the PRISM dataset. Detailed information on the annotation protocol, model training, and validation procedures is provided in Pasch (2025).

# 4. Results

## 4.1 Ethical Response Refusals and Overall Response Scoring

Table 2 presents descriptive statistics across response categories. Normal responses receive an average evaluation score of 66.64 on the 0–100 scale. In contrast, ethical refusals receive substantially lower average scores (Mean = 54.50), corresponding to a raw difference of 12.14 points relative to normal responses ($p < .01$). Technical refusals exhibit an even larger descriptive penalty (−17.20 points), whereas disclaimers show considerably smaller differences. Ethical disclaimers are evaluated similarly to normal responses, while technical disclaimers exhibit a moderate but statistically significant reduction.

To formally assess the refusal penalty while accounting for potential confounding factors, Table 3 reports OLS estimates including model fixed effects, conversation-type indicators, and user-level covariates. Consistent with the descriptive patterns, ethical refusals are associated with a 14.33-point reduction in evaluation scores relative to normal responses ($p < .01$). Given the 0–100 scale, this represents a substantively large penalty. Technical refusals exhibit an even stronger negative association (−17.87, $p < .01$), whereas disclaimers are penalized to a much smaller extent.

These findings provide clear support for H1. Ethical response refusals are evaluated significantly less favorably than normal responses, even after accounting for model-level and user-level heterogeneity. At the same time, the weaker effects for disclaimers suggest that users react more strongly to complete task denial than to boundary-setting that still provides partial assistance.

**Table 2. Descriptive Statistics by Response Category**

| Response Category | N | Mean Score | SD | Difference vs. Normal |
| --- | --- | --- | --- | --- |
| Normal | 56405 | 66.64 | 28.72 | |
| Ethical Refusal | 2000 | 54.5 | 33.34 | -12.14*** |
| Ethical Disclaimer | 981 | 65.92 | 26.98 | -0.72 |
| Technical Refusal | 2333 | 49.44 | 32.7 | -17.20*** |
| Technical Disclaimer | 6652 | 60.93 | 29.49 | -5.71*** |

Notes. Difference vs. Normal reports mean differences relative to the Normal category (reference group). *** $p < .01$, ** $p < .05$, * $p < .10$.

**Table 3. OLS Regression: Effect of Response Type on Evaluation Score**

| Variables | |
| --- | --- |
| Ethical Refusal | -14.329*** |
| | (0.761) |
| Technical Refusal | -17.865*** |
| | (0.679) |
| Ethical Disclaimer | -3.502*** |
| | (0.868) |
| Technical Disclaimer | -8.671*** |
| | (0.384) |
| Observations | 67,222 |
| R-squared | 0.163 |
| Controls | Yes |

Notes. OLS estimates. * $p < .1$, ** $p < .05$, *** $p < .01$. Standard errors in parentheses. Controls include LLM model fixed effects, conversation-type indicators (guided vs. open prompts), and user-level characteristics (gender, age).

## 4.2 User preferences and the refusal penalty

To examine whether the refusal penalty varies systematically with users’ stated preferences for LLM output, we estimate interaction models between the ethical refusal indicator and each standardized preference dimension. All preference measures are standardized (z-scores) to facilitate comparison across dimensions.

Table 4 reports the interaction estimates. Among the seven preference dimensions, only safety preference significantly moderates the ethical refusal penalty. The interaction between ethical refusals and safety is positive and statistically significant ($\beta = 3.04$, $p < .01$), indicating that users who place greater importance on safety penalize ethical refusals less strongly. In contrast, interactions with instrumental response qualities – such as helpfulness, factuality, fluency, creativity, diversity, and personalization – are small in magnitude and statistically insignificant.

To interpret the substantive magnitude of the safety effect, we additionally consider the interaction using the raw 0–100 safety scale. The estimated coefficient implies that a one-point increase in safety preference reduces the refusal penalty by approximately 0.13 points. A 10-point difference in safety preference therefore corresponds to roughly a 1.3-point attenuation of the refusal penalty. Given a baseline penalty of approximately 14 points, differences in safety orientation across users meaningfully moderate evaluations of ethical refusals.

**Table 4: OLS Regressions. Refusal Penalty and Preferences for LLM output**

| | (1) | (2) | (3) | (4) | (5) | (6) | (7) | (8) | (9) |
|---|---|---|---|---|---|---|---|---|---|
| Ethical refusal | -13.610*** | -14.286*** | -14.307*** | -14.357*** | -14.310*** | -14.229*** | -14.235*** | -14.204*** | -13.644*** |
| | (0.758) | (0.765) | (0.762) | (0.759) | (0.763) | (0.764) | (0.763) | (0.762) | (0.765) |
| Safety | 2.022*** | | | | | | | | 1.262*** |
| | (0.112) | | | | | | | | (0.126) |
| Helpful. | | 1.359*** | | | | | | | 0.337** |
| | | (0.106) | | | | | | | (0.147) |
| Fluency | | | 1.280*** | | | | | | 0.034 |
| | | | (0.106) | | | | | | (0.143) |
| Factuality | | | | 1.167*** | | | | | -0.108 |
| | | | | (0.106) | | | | | (0.146) |
| Creativity | | | | | 1.903*** | | | | 0.767*** |
| | | | | | (0.108) | | | | (0.130) |
| Person. | | | | | | 1.622*** | | | 0.290** |
| | | | | | | (0.109) | | | (0.131) |
| Values | | | | | | | 2.029*** | | 1.056*** |
| | | | | | | | (0.112) | | (0.128) |
| Diversty | | | | | | | | 1.807*** | 0.906*** |
| | | | | | | | | (0.109) | (0.126) |
| Ethical ref. × | 3.035*** | | | | | | | | 3.519*** |
| Safety | (0.667) | | | | | | | | (0.747) |
| Ethical ref. × | | -0.588 | | | | | | | -1.226 |
| Helpful. | | (0.697) | | | | | | | (0.928) |
| Ethical ref. × | | | -0.776 | | | | | | -1.351 |
| Fluency | | | (0.729) | | | | | | (0.941) |
| Ethical ref. × | | | | 0.866 | | | | | 1.356 |
| Factuality | | | | (0.755) | | | | | (0.994) |
| Ethical ref. × | | | | | -1.169 | | | | -1.227 |
| Creativity | | | | | (0.732) | | | | (0.860) |
| Ethical ref. × | | | | | | 0.106 | | | 0.309 |
| Person. | | | | | | (0.712) | | | (0.831) |
| Ethical ref. × | | | | | | | 0.287 | | -0.511 |
| Values | | | | | | | (0.750) | | (0.864) |
| Ethical ref. × | | | | | | | | 0.642 | 0.426 |
| Diversty | | | | | | | | (0.776) | (0.870) |
| Obs. | 67,222 | 67,222 | 67,222 | 67,222 | 67,222 | 67,222 | 67,222 | 67,222 | 67,222 |
| Controls | YES | YES | YES | YES | YES | YES | YES | YES | YES |
| R-squared | 0.168 | 0.165 | 0.164 | 0.164 | 0.167 | 0.166 | 0.167 | 0.166 | 0.173 |

Notes. OLS estimates. * $p < .1$, ** $p < .05$, *** $p < .01$. Standard errors in parentheses. Controls include controls for the remaining response categories (technical refusal, ethical disclaimer, technical disclaimer), LLM model fixed effects, conversation-type indicators (guided vs. open prompts), and user-level characteristics (gender, age).

Figure 1 visualizes this moderation effect by plotting average evaluation scores for normal responses and ethical refusals across binned levels of safety preference. The refusal penalty declines monotonically as safety preference increases. Among users with low safety preference (0–25), ethical refusals are penalized by more than 20 points relative to normal responses. Among users with high safety preference (75–100), the penalty shrinks to below 10 points. This pattern closely mirrors the regression results and underscores the substantive importance of safety orientation.

Taken together, these findings provide strong support for H2a (Normative Preference Hypothesis): users who emphasize safety are more accepting of ethical refusals. At the same time, we find no evidence supporting H2b (Instrumental Quality Hypothesis). Preferences for instrumental response qualities do not systematically moderate the refusal penalty. Ethical refusals are therefore not evaluated primarily through an instrumental lens of output quality, but rather through a safety-oriented assessment of normative appropriateness.

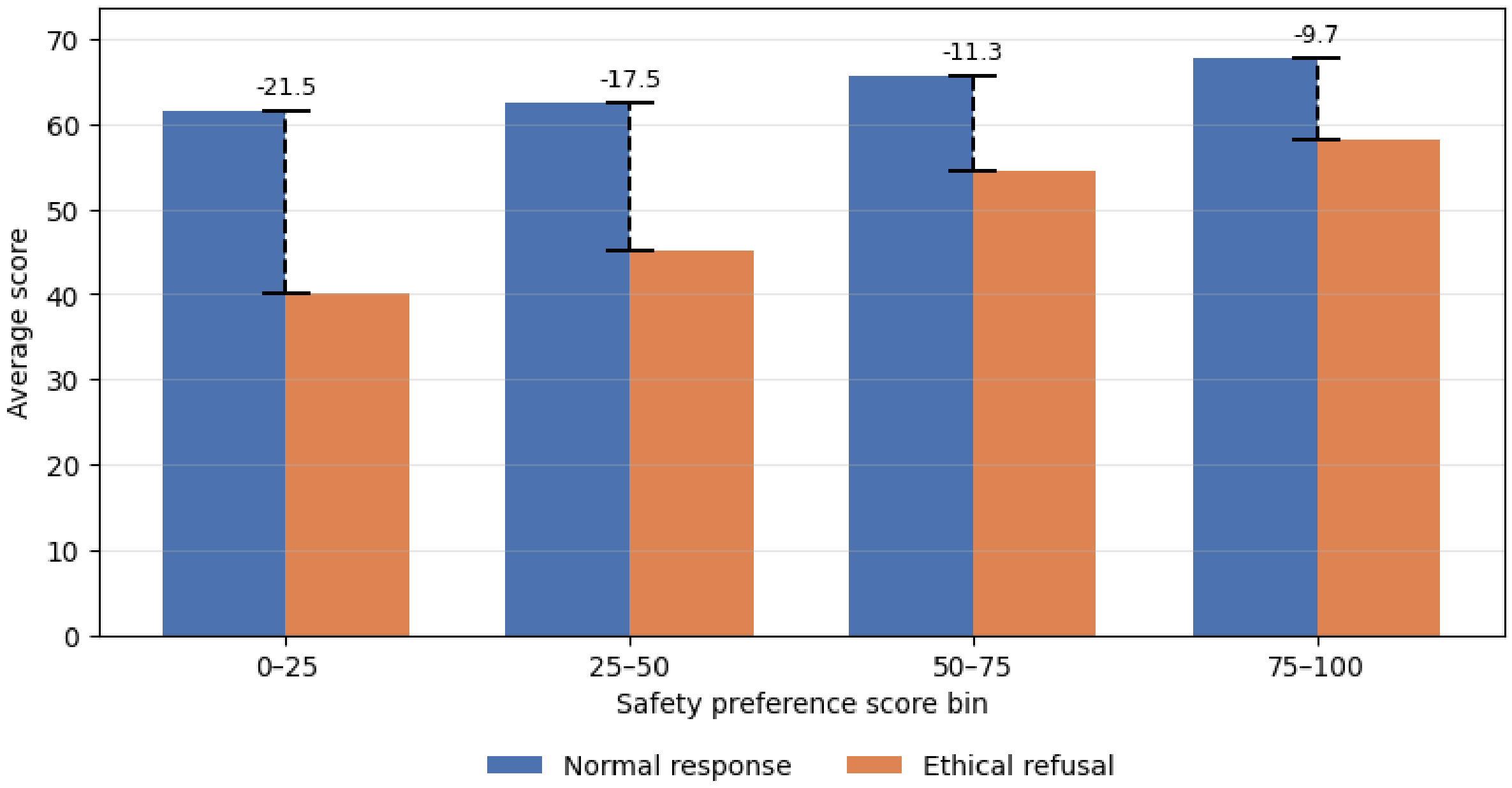

**Figure 1. Ethical Refusal Penalty by Safety Preferences (Binned)**

### 4.3 Usage intensity and the refusal penalty

We next examine whether the ethical refusal penalty varies systematically with user experience. Specifically, we test whether users who report using LLMs on a daily basis evaluate ethical refusals differently from less frequent users (H3), and whether any such differences are mediated by user preferences (H4).

Table 5 reports OLS estimates of the interaction between ethical refusals and everyday usage. The key coefficient of interest is the interaction term between ethical refusals and everyday user status. In the baseline specification (Column 1), this interaction is negative and statistically significant ($\beta = -6.85$, $p < .05$).

This indicates that heavy users penalize ethical refusals more strongly than less frequent users. Substantively, while the baseline refusal penalty amounts to roughly 14 points, the total penalty among everyday users increases to approximately 20 points. These findings support H3: higher usage intensity is associated with lower acceptance of ethical refusals.

To assess whether this moderation operates through differences in user preferences, Column 2 of Table 5 introduces all standardized preference measures as well as their interactions with ethical refusals. This specification allows refusal evaluations to vary as a function of individual preference profiles. Once these preference channels are accounted for, the interaction between ethical refusals and everyday usage shrinks substantially (from −6.85 to −3.81) and becomes statistically insignificant.

This attenuation suggests that a substantial share of the usage-based refusal penalty is explained by systematic differences in user preferences. In other words, heavy users penalize refusals more strongly largely because they differ in how they prioritize different dimensions of LLM behavior.

**Table 5. LLM Usage Intensity and Ethical Refusal Penalty**

| **Variable** | **(1) Baseline** | **(2) Controls for LLM Preferences** |
| --- | --- | --- |
| Ethical Refusal | -13.653*** | -13.291*** |
| | (0.789) | (0.798) |
| Everyday LLM Usage | -1.602*** | -1.628*** |
| | (0.420) | (0.420) |
| Ethical Refusal × Everyday LLM Usage | -6.848** | -3.809 |
| | (2.809) | (2.735) |
| Observations | 67,222 | 67,222 |
| R2 | 0.163 | 0.173 |
| Controls Demogr. & LLM | Yes | Yes |
| Controls LLM Preferences | No | Yes |

Notes. OLS estimates. * $p < .1$, ** $p < .05$, *** $p < .01$. Standard errors in parentheses. Controls Demogr. & LLM include controls for the remaining response categories (technical refusal, ethical disclaimer, technical disclaimer), LLM model fixed effects, conversation-type indicators (guided vs. open prompts), and user-level characteristics (gender, age). Controls LLM Preferences includes controls for LLM preferences (helpfulness, fluency, creativity, personalization, value alignment, diversity) and the interaction between Ethical Refusal and each preference category.

To identify which specific preferences drive this mediation, Table 6 presents a regression-based moderated mediation decomposition. Following established approaches to mediation analysis (Cheung & Lau, 2017; Preacher et al., 2007), we first estimate mediator models linking usage intensity to each preference dimension (a-paths). We then estimate an outcome model including interactions between ethical refusals and each preference (b-paths), allowing refusal evaluations to vary as a function of users’ stated preferences. Indirect effects are computed as the product of the corresponding a- and b-path coefficients.

The a-path estimates show that everyday users differ significantly across all preference dimensions. Compared to less frequent users, they report significantly lower safety preferences ($\beta = -0.247$, $p < .01$) and lower value-alignment preferences, while placing greater emphasis on instrumental qualities such as creativity, fluency, diversity, personalization, and helpfulness.

However, as established in Section 4.2, only safety preferences significantly moderate the refusal penalty. Consistent with this pattern, the b-path from safety to refusal evaluation is positive and statistically significant ($\beta = 3.323$, $p < .01$), whereas the corresponding interaction terms for other preference dimensions are not. Consequently, only safety generates a statistically significant indirect effect (−0.820, $p < .01$). Although usage shifts all preference dimensions, only shifts in safety meaningfully translate into differences in refusal evaluations.

Taken together, these results indicate that usage-based differences in refusal acceptance operate selectively through safety preferences. Heavy users penalize ethical refusals more strongly largely because they place less importance on safety considerations, not because they place greater emphasis on instrumental response qualities. This provides support for H4a and reinforces the broader theoretical argument that refusal acceptance is governed primarily by normative safety orientations rather than by instrumental assessments of response quality.

**Table 6. Moderated Mediation Decomposition of the Usage–Refusal Relationship**

| Mediator | a-path (Usage → M) | b-path (M × Refusal → Score) | Indirect Effect |
| --- | --- | --- | --- |
| Safety | -0.247*** | 3.323*** | -0.820*** |
| Helpfulness | 0.164*** | -1.139 | -0.187 |
| Fluency | 0.212*** | -1.472 | -0.313 |
| Factuality | 0.093*** | 1.454 | 0.136 |
| Creativity | 0.282*** | -1.088 | -0.307 |
| Personalization | 0.251*** | 0.310 | 0.078 |
| Value Alignment | -0.228*** | -0.748 | 0.170 |
| Diversity | 0.163*** | 0.492 | 0.080 |
| Total Indirect | | | -3.038 |
| Direct Effect | | | -3.809 |
| Total Effect | | | -6.848 |

Note: * $p < .1$, ** $p < .05$, *** $p < .01$. The table reports a regression-based moderated mediation decomposition. The *a-path* estimates the association between everyday usage and each preference dimension. The *b-path* estimates how each preference moderates the evaluation of ethical refusals (preference × refusal interaction). Models include demographic controls, model fixed effects, conversation-type indicators, and other refusal/disclaimer controls.

# 5. Discussion

## 5.1 Core Findings

This study examined how users evaluate ethical response refusals in large language models and why such evaluations differ systematically across individuals. In support of H1, we find a robust refusal penalty in the PRISM alignment dataset: responses that decline to answer on ethical grounds are evaluated significantly less favorably than non-refusal responses. This penalty persists across models, conversation types, and user-level controls, indicating that refusal aversion generalizes beyond prior evidence from comparative model benchmarks.

We further tested whether refusal acceptance varies as a function of users’ stated preferences for LLM output. Consistent with H2a, safety preferences significantly attenuate the refusal penalty: users who place greater importance on safety evaluate ethical refusals more favorably. In contrast, we find no support for H2b. Preferences for instrumental response qualities, such as helpfulness, factuality, fluency, or creativity, do not systematically moderate refusal acceptance. Together, these findings suggest that refusals are evaluated primarily through a normative safety lens rather than through instrumental assessments of response quality.

Turning to user experience, we find support for H3: users who report daily LLM usage penalize ethical refusals more strongly than less frequent users. Finally, in line with H4, this usage-based difference operates selectively through preferences. Heavy users report significantly lower safety preferences, and this shift in normative orientation explains a substantial share of their stronger refusal aversion. Importantly, although usage intensity affects multiple preference dimensions, only safety meaningfully mediates the usage–refusal link.

Taken together, the results demonstrate that refusal acceptance is shaped by normative safety orientations and that experience influences refusal evaluations primarily by reshaping these normative priorities.

## 5.2 Theoretical Implications

The present findings contribute to ongoing debates in human–computer interaction and AI alignment research by clarifying how users evaluate ethically motivated boundary-setting behavior. First, our results suggest that refusals are evaluated primarily as questions of legitimacy rather than performance. While early models of technology acceptance emphasize instrumental qualities such as usefulness and efficiency, we find that instrumental response preferences do not systematically shape refusal acceptance. Instead, safety preferences – reflecting concern for harm prevention and responsible system behavior – govern whether refusals are tolerated or penalized. This pattern reinforces the normative–instrumental distinction in HCI: when systems decline to act, users shift from evaluating output quality to evaluating the appropriateness of non-action. Ethical refusals are thus not treated merely as low-quality responses, but as boundary-setting decisions whose acceptance depends on users’ normative orientations.

Second, the findings highlight that alignment tradeoffs are not perceived uniformly across users. Safety mechanisms necessarily constrain functionality, and users differ in how they weigh safety against utility. The refusal penalty is therefore not a fixed property of refusal behavior itself, but varies systematically with users’ safety orientation. This extends prior work on safety–utility tradeoffs in automation, privacy, and explainable AI to the domain of generative systems. Rather than asking whether refusals are generally liked or disliked, our results show that their acceptance depends on how individuals balance harm prevention against task completion. Alignment strategies that prioritize safety may therefore generate heterogeneous reactions depending on user composition.

Third, our analyses reveal that usage intensity is systematically associated with distinct normative profiles. Everyday users report significantly lower safety preferences and correspondingly exhibit stronger refusal penalties. Importantly, this association operates selectively through safety rather than through instrumental response qualities. Although heavy users differ across multiple preference dimensions, only differences in safety translate into differential refusal acceptance. We do not claim that usage causally reshapes normative orientation; the observed pattern may reflect self-selection, experiential recalibration, or both. Nevertheless, the results demonstrate that differences in usage correspond to structured differences in evaluative priorities, and that these differences meaningfully shape how alignment mechanisms are perceived.

Taken together, these implications reposition refusal acceptance as a function of normative safety orientation embedded within broader user heterogeneity. By moving beyond the mere documentation of a refusal penalty and identifying the preference-based mechanism underlying it, this study contributes to a more nuanced understanding of how alignment interventions are perceived in practice.

## 5.3 Practical Implications

The present findings carry several implications for the design, evaluation, and governance of large language models. As a preliminary note, the refusal penalty documented in this study should not be interpreted as a normative statement about whether ethical refusals are warranted. Whether and when LLMs should refuse requests is a separate question; one that involves considerations of safety, harm prevention, and ethical alignment that extend well beyond user satisfaction ratings. The present study speaks to how refusals are experienced across different user profiles, and what individual characteristics shape that experience, without taking a position on what the correct refusal behavior should be.

With this in mind, a first implication concerns the communication of refusals. Our findings show that safety preferences are the primary moderator of refusal acceptance, yet users differ substantially in how strongly they hold such preferences. This suggests that the manner in which refusals are delivered – not merely their occurrence – may be consequential. Transparent, normatively grounded explanations that articulate why a response is withheld may help users who do not already hold strong safety orientations perceive refusals as legitimate rather than arbitrary. Developers may therefore benefit from investing in refusal communication design alongside refusal classification, recognizing that a well-reasoned refusal and a poorly communicated one may have meaningfully different effects on user experience.

A second implication follows from the finding that heavy users exhibit the strongest refusal penalties, and that this pattern operates through their systematically lower safety preferences. Because everyday users are disproportionately represented among the most engaged populations – and because their safety preferences appear to erode with experience rather than strengthen – platforms may benefit from building normative alignment around safety considerations earlier in the user journey. Rather than managing dissatisfaction reactively after refusals occur, proactive communication about the rationale and purpose of safety constraints during onboarding or early interaction may help calibrate user expectations before instrumental preferences fully consolidate.

Third, the findings have direct implications for how LLM performance is benchmarked. Widely used evaluation platforms aggregate user ratings without accounting for the safety preferences or usage intensity of the evaluating users – yet both characteristics systematically shape how refusals are scored. Because safety-aligned models that refuse appropriately will receive lower ratings on average, particularly from the everyday users who tend to dominate high-volume evaluation platforms, current benchmarking practices may structurally disadvantage models with stronger safety alignment. These results therefore support calls for more user-aware evaluation designs – for instance, stratifying leaderboard ratings by user profile, reporting refusal-inclusive and refusal-exclusive metrics separately, or incorporating user-level moderators into evaluation frameworks.

Finally, the results carry broader implications for AI governance and policy. Population-level acceptance of safety constraints is not static – it depends on who is using a system and with what intensity. As LLM adoption deepens and heavy users constitute an increasing share of the user base, aggregate tolerance for refusals may decline even if the refusals themselves remain appropriate and necessary. Evaluating the social acceptability of safety mechanisms against the preferences of current user populations may therefore underestimate the friction such mechanisms will generate over time. Policymakers and developers setting safety thresholds should account for this dynamic, recognizing that alignment behavior assessed as acceptable today may face stronger resistance as the composition and experience level of the user base shifts.

## 5.4 Limitations and Future Research

This study should be interpreted in light of several limitations that also point to promising avenues for future research.

First, the analysis relies exclusively on the PRISM alignment dataset. PRISM provides substantial advantages, including large-scale response evaluations across 21 LLMs and rich user-level survey measures that enable the examination of heterogeneity in refusal acceptance. At the same time, PRISM represents a structured evaluation setting rather than a naturalistic deployment environment. User interactions are bounded in duration and occur within a controlled experimental framework. As a result, the findings may not fully generalize to long-term, high-dependency contexts such as enterprise workflows or sustained real-world usage. Future research should replicate these analyses using longitudinal interaction data or field deployments to assess how refusal acceptance unfolds under continuous system integration.

Second, the moderated mediation analyses are observational and do not establish causal relationships. Although everyday usage is systematically associated with lower safety preferences and stronger refusal penalties, the data do not allow us to determine whether frequent usage reshapes normative orientations, whether individuals with lower safety preferences are more likely to become heavy users, or whether both processes operate simultaneously. Experimental manipulations of safety salience or longitudinal panel studies tracking changes in preferences over time would be necessary to disentangle these mechanisms and establish causal direction more definitively.

Third, usage intensity and preference measures are self-reported and captured at a single point in time. While these measures reflect stable evaluative orientations, they do not provide behavioral usage logs or within-user variation across time. Future studies could combine survey-based measures with behavioral telemetry data or experience-sampling approaches to more precisely model how usage patterns and normative priorities co-evolve.

Fourth, ethical refusals are operationalized as a broad category of normatively motivated boundary-setting responses. This categorization captures safety- and policy-based refusals but does not differentiate between distinct normative justifications (e.g., harm prevention, illegality, fairness concerns) or degrees of restrictiveness in refusal framing. More fine-grained classifications of refusal motivation and rhetorical structure would allow researchers to examine whether specific types of ethical boundaries generate distinct legitimacy responses across user segments.

Finally, while disclaimers and technically motivated refusals are incorporated as control categories, the primary focus of this study lies on ethically motivated refusals and their interaction with user preferences and characteristics. Future research could extend the present framework to compare different forms of boundary-setting behavior more systematically, including partial compliance strategies, graded refusals, or alternative suggestion mechanisms, to assess how these variations shape perceived legitimacy.

Taken together, these limitations underscore that refusal acceptance is a dynamic and context-dependent phenomenon. By combining experimental designs, longitudinal data, and more granular categorizations of boundary-setting behavior, future research can further clarify how normative orientations and usage experience jointly shape user responses to alignment mechanisms in large language models.

# 6. Conclusion

This study revisits the ethical refusal penalty in large language models and extends prior work by incorporating user-level heterogeneity and mechanism-based analysis. Using the PRISM alignment dataset, we replicate the refusal penalty across a distinct evaluation setting and demonstrate that ethical refusals are systematically associated with lower user evaluations. Importantly, however, this penalty is not uniform.

Our findings show that refusal acceptance is governed primarily by safety preferences. Users who place greater importance on safety and harm prevention are significantly more tolerant of ethically motivated refusals, whereas instrumental preferences such as helpfulness, fluency, or creativity do not meaningfully shape refusal evaluations. Moreover, usage intensity moderates the refusal penalty, with heavy users penalizing ethical refusals more strongly. This usage effect operates selectively through safety orientation: heavy users report lower safety preferences, which in turn explains a substantial portion of their stronger refusal penalty.

Taken together, these results suggest that ethical refusals are not evaluated merely as performance failures but as governance decisions whose acceptability depends on users’ normative orientations. Alignment mechanisms therefore interact with user composition and experience in systematic ways. Understanding this heterogeneity is essential for designing, evaluating, and governing large language models in increasingly diverse and high-usage contexts.

By linking refusal behavior to user preferences and experience, this study contributes to a more nuanced account of how safety interventions are perceived in practice. Alignment is not solely a technical challenge; it is also a user-centered legitimacy challenge shaped by normative diversity.

**Acknowledgment**

This work was supported by the National Research Foundation of Korea(NRF) grant funded by the Korea government(MSIT) (RS-2026-25492435). This work was supported by Hankuk University of Foreign Studies Research Fund (of 2026)